\documentclass[twocolum,letterpaper]{IEEEtran}

\usepackage{authblk} % For affiliations

\usepackage{url}
\usepackage{array,tabularx}

\usepackage{graphicx}

\usepackage{amsmath,amssymb,amsthm}

\newtheorem{theorem}{Theorem}[section]   % Numbered by section (e.g., 1.1)
\newtheorem{lemma}[theorem]{Lemma}        % Shares the theorem counter
\newtheorem{proposition}{Proposition}       % Shares the theorem counter

\usepackage{siunitx}
\usepackage{subcaption}

\newcommand{\myvec}[1]{\boldsymbol{#1}} %vectors
\DeclareMathOperator{\diff}{\mathrm{d}}
\DeclareMathOperator{\tr}{\mathrm{tr}}

\begin{document}
% the \title command
\title{Non-autonomous Optimal Formation Control of Multi-agent Systems via Voronoi Tessellation and Kullback-Leibler Divergence}

\author[1]{Ruiming Zheng}
\author[1]{Davide Spinello}
\affil[1]{Department of Mechanical Engineering at the University of Ottawa, Ottawa, ON Canada (e-mail: \{rzhen014, dspinell\}@uottawa.ca).}

\maketitle

% the abstract environment
\begin{abstract}
We propose a non-autonomous motion control framework for teams of kinematic agents operating in a two-dimensional planar workspace, where group formations and trajectories are governed by a time-varying target density function. Building upon non-autonomous area coverage control, we formulate a multi-objective optimization index combining a locational coverage metric with the Kullback–Leibler divergence, where the target density serves simultaneously as the coverage risk field and the reference distribution. The proposed non-autonomous state-feedback control law is proven to minimize the cost index and asymptotically drive the agents along the trajectories of its evolving stationary points using Barbalat's Lemma. Under this framework, agents converge to generalized composite stationary points that optimize locational coverage while matching the time-varying spatial statistics of the target density. Constraining the target distribution's spatial footprint enables collision-free navigation within confined environments. \newline
\end{abstract}

%\begin{keywords}
%Voronoi tessellations, area coverage control, Kullback–Leibler divergence, multi-agent systems, non-autonomous systems.
%\end{keywords}

%\maketitle

%\thanks{
%Ruiming Zheng and Davide Spinello are with the Department of Mechanical Engineering at the University of Ottawa, Ottawa, ON Canada (e-mail: \{rzhen014, dspinell\}@uottawa.ca).
%* Corresponding author.
%}

%\runningtitle{2026}{Ruiming Zheng and Davide Spinello}{Non-autonomous Formation Control via Voronoi Tessellation and KL Divergence}{xxx}{xxxx}{x}

\section{\MakeUppercase Introduction} % In the IJCAS template section headers are capitalized

Coordinated networked systems of mobile agents have emerged across numerous engineering domains, driven by advancements in communication technologies, embedded computation, and distributed control theory. Representative applications include navigation and collision avoidance in cluttered environments \cite{c1}, cooperative formation tracking \cite{c2}, macroscopic abstraction and control of large robotic swarms \cite{c3}, and optimal area coverage control \cite{cortes,c5,c6,c7,c8,c9,kennedyGeneralizedCoverageControl2019}. In area coverage control, mobile agents are deployed across a workspace to optimize a locational sensing performance metric. This metric weighs the sensing capabilities of individual agents by an underlying spatial field, often called the risk density, which quantifies local importance. Consequently, subregions with elevated risk demand a greater allocation of resources in the form of a denser deployment of agents.

For time-invariant environments, Cort{\'e}s et al.~\cite{cortes} established the foundational framework for non-uniform coverage control and its intrinsic connection to Lloyd's algorithm \cite{Lloyd}, a gradient-descent scheme that drives agents to the fixed points of the coverage metric. In this optimal configuration, known as a centroidal Voronoi tessellation, each agent resides at the centre of mass of its respective Voronoi cell. Beyond coverage control, Voronoi partitions have found widespread application in pedestrian flow density estimation \cite{c11,c12}, crowd collision avoidance \cite{c14,c15}, robotic path planning \cite{c16}, image stitching \cite{Laraqui2016ImageMU}, proximity query algorithms \cite{DeGyvesOriam2013PQfC}, and numerical quadrature \cite{c17}.

Generalizing area coverage to dynamic, time-varying environments introduces substantial theoretical challenges, as the time-dependence of the risk density induces environmental drift, rendering the closed-loop system non-autonomous. In this regime, standard Lloyd descent is insufficient because the optimal centroids evolve continuously along time-varying trajectories. Lee et al.~\cite{c5} addressed this non-autonomous tracking problem, proving that optimality is maintained provided the initial swarm configuration is already centroidal. Miah et al.~\cite{c6} subsequently unified the transient and steady-state tracking phases through a generalized Lloyd algorithm that enables agents to configure themselves asymptotically while tracking time-varying centroids. Further extensions of dynamic coverage in diffusive environments were explored in \cite{c7}. More recently, non-autonomous optimal coverage was extended to higher-order Voronoi partitions in \cite{li2024higherorder}. In a different development, Ref.~\cite{c9} modelled the collective density of the agent swarm as a Gaussian mixture, employing an interpolated feedforward velocity term to drive the collective distribution toward a static target profile. 

Beyond Gaussian mixture models, macroscopic swarm density control has been investigated through alternative paradigms, including Mean-Field Games \cite{wang2022mean} and Probabilistic Swarm Guidance via Markov chains \cite{bandyopadhyay2017probabilistic}. While these frameworks scale effectively with large populations by relaxing inter-agent coordination requirements, they do not enforce local locational optimization, which can lead to irregular agent clustering. Furthermore, while Optimal Transport formulations (such as Wasserstein gradient flows) can align discrete agents with continuous distributions, they generally incur heavy computational overhead and lack closed-form feedback solutions for real-time execution. In our context, the Kullback–Leibler (KL) divergence offers an important advantage: when evaluated between bivariate normal distributions, it yields an exact, closed-form analytic expression in terms of the distribution moments. This enables integration with the classical Voronoi coverage metric into a unified multi-objective optimization index.

Despite these advancements, an open theoretical and practical gap remains. Pure coverage control optimizes local sensing partitions but cannot independently govern the macroscopic shape, dispersion, or orientation of the swarm. Conversely, macroscopic density tracking methods govern global swarm statistics but lack local locational optimality and space-filling properties. Our preliminary conference work \cite{ZhengSpinelloCDC2024} established the feasibility of combining Voronoi coverage with KL divergence, but it is restricted to static, time-invariant target distributions (the autonomous case), with stability proven via LaSalle's Invariance Principle.

To resolve these limitations, we develop a non-autonomous optimal control framework for teams of kinematic agents tasked with covering a two-dimensional environment while collectively tracking an evolving bivariate Gaussian target density in both position and statistical moments. The two objectives are coupled since the target density appears in the coverage metric. The main contributions of this work are summarized as follows:

\begin{enumerate}

    \item \textbf{Non-Autonomous Multi-Objective Formulation}: We formulate a unified performance index integrating a time-varying Voronoi coverage metric with a dynamic Gaussian KL divergence term, wherein the target density serving as the spatial coverage weighting field is simultaneously and collectively tracked in its statistical moments. We prove that the spatial configuration gradient factorizes into a symmetric negative-definite weight matrix multiplying generalized, time-varying composite stationary points.
    
    \item \textbf{Feedforward Control Law and Non-Autonomous Stability}: We synthesize a distributed state-feedback control law incorporating a normalized feedforward term that actively cancels the environmental drift. Asymptotic tracking of the evolving stationary points is rigorously proven using Barbalat's Lemma.
    
    \item \textbf{Navigation via Macroscopic Statistical Confinement}: We demonstrate through numerical simulations in an L-shaped tunnel scenario that tailoring and confining the target density's statistical confidence ellipse allows the multi-agent formation to safely negotiate constrained environments while maintaining inter-agent spacing and avoiding boundary collisions.
    
\end{enumerate}

The remainder of the paper is organized as follows. Section~\ref{sec:formulation} presents the agent kinematics, the statistical swarm abstraction, and the multi-objective performance index. Section~\ref{sec:main} derives the non-autonomous control law and presents the stability proof via Barbalat's Lemma. Section~\ref{sec:simulation} validates the theoretical findings in an L-shaped tunnel simulation, and Section~\ref{sec:conclusion} concludes the paper.

%===========================
\section{\MakeUppercase{Problem Formulation}}
\label{sec:formulation}

\subsection{Agents' Dynamics and Collective Density}

We consider a team of $n$ networked mobile agents deployed in a bounded, convex spatial workspace $\Omega \subset \mathbb{R}^2$. Each agent is governed by single-integrator kinematics:
\begin{align}
\dot{\myvec{p}}_{i}(t) = \myvec{u}_{i}(t), \quad i \in \{1, \dots, n\}, \label{eq:integrator}
\end{align}
where $\myvec{p}_{i}(t) = \left[x_{i}(t), y_{i}(t)\right]^\top \in \Omega$ is the position of the $i$-th agent, and $\myvec{u}_{i}(t) = \left[u_{xi}(t), u_{yi}(t)\right]^\top \in \mathbb{R}^2$ is its velocity control input, both defined with respect to a common Cartesian coordinate frame spanning $\Omega$. The aggregated configuration and control vectors of the multi-agent system are defined, respectively, as $\myvec{P} = [\myvec{p}_{1}^\top, \dots, \myvec{p}_{n}^\top]^\top \in \mathbb{R}^{2n}$ and $\myvec{U} = [\myvec{u}_{1}^\top, \dots, \myvec{u}_{n}^\top]^\top \in \mathbb{R}^{2n}$.

The inter-agent communication network is assumed to have a fully connected and synchronous topology, allowing all agents to share their state information. While relaxing this assumption to distributed, proximity-based topologies is an important direction, it is beyond the scope of this work; detailed treatments of communication topologies compatible with Voronoi coverage can be found in \cite{cortes}.

Inspired by \cite{c3,c9}, the macroscopic spatial formation of the swarm is abstracted into a continuous bivariate normal distribution whose parameters are derived from the instantaneous agent coordinates. The corresponding collective density function is given by
\begin{align}
\phi_{P}(\myvec{q}, \myvec{P}) = \frac{\exp \left(-\frac{1}{2}\left(\myvec{q}-\myvec{\mu}_{P}\right)^\top \myvec{\Sigma}_{P}^{-1}\left(\myvec{q}-\myvec{\mu}_{P}\right)\right)}{2 \pi\sqrt{\det \myvec{\Sigma}_{P}}}, \label{eq:phip}
\end{align}
where $\myvec{q} = \left[x, y\right]^\top \in \Omega$, while $\myvec{\mu}_{P} \in \mathbb{R}^2$ and $\myvec{\Sigma}_{P} \in \mathbb{R}^{2\times2}$ denote the empirical mean and the unbiased sample covariance matrix of the swarm, defined respectively by
\begin{subequations}\label{eq:moments}
\begin{align}
\myvec{\mu}_{P} &= \frac{1}{n} \sum_{i=1}^{n} \myvec{p}_{i}, \label{eq:mu} \\
\myvec{\Sigma}_{P} &= \frac{1}{n-1} \sum_{i=1}^{n}\left(\myvec{p}_{i}-\myvec{\mu}_{P}\right)\left(\myvec{p}_{i}-\myvec{\mu}_{P}\right)^\top. \label{eq:sigma}
\end{align}
\end{subequations}
Provided $n \ge 3$ and the agents are not strictly collinear, $\myvec{\Sigma}_{P}$ is symmetric positive definite with entries $[\myvec{\Sigma}_{P}]_{11} = \sigma_{Px}^2$, $[\myvec{\Sigma}_{P}]_{22} = \sigma_{Py}^2$, and $[\myvec{\Sigma}_{P}]_{12} = [\myvec{\Sigma}_{P}]_{21} = \rho_P \sigma_{Px}\sigma_{Py}$ in the Cartesian basis, where $\sigma_{Px}, \sigma_{Py} > 0$ denote the spatial standard deviations along the Cartesian axes, and $\rho_P \in (-1, 1)$ is the correlation coefficient. Throughout this paper, $\Vert\cdot\Vert$ denotes the Euclidean vector norm (or the induced matrix 2-norm), while $\Vert\cdot\Vert_F$ denotes the matrix Frobenius norm, $\Vert\myvec{A}\Vert_F = \sqrt{\tr(\myvec{A}^\top \myvec{A})}$.

%--------------
\subsection{Time-Varying Target Density}

A reference spatial field defined over $\Omega$ assigns a weighting value to each point $\myvec{q} \in \Omega$. In locational optimization problems, this distribution is referred to as the risk density, which quantifies the relative importance or demand across different regions of the workspace \cite{c6}. In this work, the target profile is modelled as a time-varying bivariate Gaussian density whose evolution is governed by its statistical moments:
\begin{align}
& \phi_{d}(\myvec{q}, t) \nonumber
\\
& \quad = \frac{\exp \left(-\frac{1}{2}\left(\myvec{q}-\myvec{\mu}_{d}(t)\right)^\top \myvec{\Sigma}_{d}(t)^{-1}\left(\myvec{q}-\myvec{\mu}_{d}(t)\right)\right)}{2 \pi\sqrt{\det \myvec{\Sigma}_{d}(t)}}, \label{eq:phid}
\end{align}
where $\myvec{\mu}_{d}(t) \in \mathbb{R}^2$ and $\myvec{\Sigma}_{d}(t) \in \mathbb{R}^{2\times2}$ denote the time-varying target mean and covariance matrix, respectively. 

We assume that the target moments are continuously differentiable with uniformly bounded velocities, satisfying $\sup_{t \ge 0} \|\dot{\myvec{\mu}}_d(t)\| < \infty$ and $\sup_{t \ge 0} \|\dot{\myvec{\Sigma}}_d(t)\|_F < \infty$. Furthermore, $\myvec{\Sigma}_d(t)$ is assumed to be uniformly positive definite and bounded, such that $\underline{\sigma} \myvec{I}_2 \le \myvec{\Sigma}_d(t) \le \bar{\sigma} \myvec{I}_2$ for positive constants $\underline{\sigma}, \bar{\sigma} > 0$ across all $t \ge 0$. Geometrically, this ensures that the target distribution never collapses onto a line segment or disperses beyond $\Omega$, guaranteeing that the spatial and temporal gradients of the reference density remain uniformly bounded.

%----------------
\subsection{Non-Autonomous Multi-Objective Performance Index}

In optimal sensor deployment, a mobile sensor network partitions the workspace $\Omega$ into a Voronoi tessellation $\mathcal{V} = \{\mathcal{V}_1, \dots, \mathcal{V}_n\}$ \cite{cortes}. Each cell $\mathcal{V}_{i}$ represents the region assigned to the $i$-th agent, defined as the set of points for which agent $i$ provides the lowest sensing penalty (or best sensing quality). Adopting the standard quadratic sensing penalty function in terms of the Euclidean distance $r_i = \|\myvec{q} - \myvec{p}_i\|$ \cite{cortes}:
\begin{align}\label{eq:sensor}
f\left(r_i\right) = r_i^2 = \|\myvec{q} - \myvec{p}_i\|^2,
\end{align}
the corresponding Voronoi partition of $\Omega$ is generated by
\begin{align}
\mathcal{V}_i = \left\{\myvec{q} \in \Omega \mid \|\myvec{q} - \myvec{p}_i\| \leq \|\myvec{q} - \myvec{p}_j\|, \; \forall j \neq i\right\}. \label{eq:Voronoi}
\end{align}
Taking $\phi_d(\myvec{q}, t)$ as the underlying weighting field, the time-varying mass and centroid of the $i$-th cell are given by
\begin{subequations}\label{eq:cell_moments}
\begin{align}
m_i(t) &= \int_{\mathcal{V}_i} \phi_d(\myvec{q}, t) \diff \Omega, \label{eq:mi} \\
\myvec{c}_i(t) &= \frac{1}{m_i(t)} \int_{\mathcal{V}_i} \myvec{q} \phi_d(\myvec{q}, t) \diff \Omega, \label{eq:ci}
\end{align}
\end{subequations}
where $\diff \Omega$ denotes the differential area element of the workspace $\Omega$. The non-autonomous area coverage metric is defined as \cite{c6}:
\begin{align}
H(\myvec{P}, t) = \sum_{i=1}^n \int_{\mathcal{V}_i} \|\myvec{q} - \myvec{p}_i\|^2 \phi_d(\myvec{q}, t) \diff \Omega = \sum_{i=1}^n H_i(\myvec{P}, t). \label{eq:H}
\end{align}
When the generators coincide with the cell centroids ($\myvec{p}_i = \myvec{c}_i$ for all $i$), the configuration forms a centroidal Voronoi tessellation, which minimizes $H$. In that case, each summand $H_i$ represents the polar moment of inertia of cell $\mathcal{V}_i$ about $\myvec{p}_i$, denoted $I_{\mathcal{V}_i, \myvec{p}_i}$. By the parallel-axis theorem \cite{c26}, the total moment of inertia with respect to the global workspace centroid $\myvec{c}_\Omega = \sum_{i=1}^n m_i \myvec{c}_i / \sum_{i=1}^n m_i$ satisfies
\begin{align}
I_{\Omega, \myvec{c}_\Omega} = \sum_{i=1}^n \left(I_{\mathcal{V}_i, \myvec{p}_i} + m_i\Vert \myvec{c}_\Omega - \myvec{p}_i \Vert^2\right).
\end{align}
Although the mechanical moment of inertia and statistical covariance both quantify spatial dispersion about a central point, a centroidal Voronoi configuration minimizes the locational coverage penalty rather than the statistical moment error. Hence, pure coverage control cannot independently regulate the collective covariance of the swarm, necessitating a complementary statistical tracking objective.

To address this limitation, we incorporate the Kullback--Leibler divergence to quantify the discrepancy between the swarm's collective density $\phi_P$ and the target density $\phi_d$. Between two bivariate Gaussian distributions, the KL divergence of $\phi_P$ relative to $\phi_d$ admits the closed-form expression \cite{c23}:
\begin{align}
D\bigl(\phi_P \Vert \phi_d\bigr) &= \frac{1}{2}\Bigl( \left(\myvec{\mu}_d-\myvec{\mu}_P\right)^\top \myvec{\Sigma}_d^{-1}\left(\myvec{\mu}_d-\myvec{\mu}_P\right) \nonumber \\
&\quad + \tr \left(\myvec{\Sigma}_d^{-1} \myvec{\Sigma}_P\right) - \ln \frac{\det \myvec{\Sigma}_P}{\det \myvec{\Sigma}_d} - 2 \Bigr), \label{eq:KL}
\end{align}
where $D \in [0, \infty)$, and $\tr(\cdot)$ denotes the matrix trace. Minimizing \eqref{eq:KL} drives the swarm's empirical mean and covariance toward those of the reference density, attaining its global minimum $D = 0$ if and only if $\myvec{\mu}_P = \myvec{\mu}_d$ and $\myvec{\Sigma}_P = \myvec{\Sigma}_d$. Note that expression \eqref{eq:KL} evaluates the KL divergence of the unconstrained Gaussian density models over $\mathbb{R}^2$. When the swarm formation and target distribution remain inside the interior of $\Omega$ (as ensured by the confidence ellipse confinement), the truncation boundary effects are negligible, preserving the closed-form gradient in \eqref{eq:gradD}.

To simultaneously optimize local area coverage and match the macroscopic target statistics, we formulate the composite performance index \cite{ZhengSpinelloCDC2024}:
\begin{align}
J(\myvec{P}, t) = \alpha H(\myvec{P}, t) + \beta D(\myvec{P}, t), \label{eq:J}
\end{align}
where $\alpha > 0$ and $\beta > 0$ are weighting parameters that balance locational coverage against statistical density tracking. In \eqref{eq:J}, with a slight abuse of notation, we write $D(\myvec{P}, t) \equiv D\bigl(\phi_P \Vert \phi_d\bigr)$ to emphasize that the KL divergence depends on the agents' collective state $\myvec{P}$ through the empirical moments \eqref{eq:moments} and on time $t$ through the target moments \eqref{eq:phid}. 

The control objective is to design a state-feedback law $\myvec{u}_i(t)$ for system \eqref{eq:integrator} such that the multi-agent configuration asymptotically tracks the time-varying stationary manifold of $J(\myvec{P}, t)$:
\begin{align}
\lim_{t \to \infty} \left\Vert \frac{\partial J}{\partial \myvec{p}_i}(\myvec{P}(t), t)\right\Vert = 0, \quad \forall i \in \{1, \dots, n\}, \label{eq:problem}
\end{align}

%=====================
\section{\MakeUppercase{Main Results}}
\label{sec:main}

This section develops the non-autonomous control framework to achieve the objective formulated in \eqref{eq:problem}. First, we show that the spatial gradient of the composite cost factorizes into a negative-definite matrix multiplying the error from an evolving composite critical point. Next, we synthesize the non-autonomous state-feedback law that cancels the environmental drift and prove asymptotic convergence via Barbalat's Lemma.

%=======================
\subsection{Critical Points and Gradient Factorization}

Before introducing the non-autonomous distributed feedback law, we analyze the stationary points of the composite cost index $J(\myvec{P}, t)$ defined in \eqref{eq:J}. In our preliminary work on the autonomous case \cite{ZhengSpinelloCDC2024}, these points constituted the largest invariant set under time-invariant conditions. In the present non-autonomous setting, these stationary points evolve continuously due to the environmental drift induced by the time-varying target density $\phi_d(\myvec{q}, t)$.

The spatial gradient of the area coverage metric $H$ with respect to the position $\myvec{p}_i$ of the $i$-th agent is given by \cite{cortes,c6}:
\begin{align}
\frac{\partial H}{\partial \myvec{p}_i} &= \int_{\mathcal{V}_i} 2\left(\myvec{p}_i-\myvec{q}\right) \phi_d(\myvec{q}, t) \diff \Omega \nonumber \\
&= -2m_i\left(\myvec{c}_i-\myvec{p}_i\right), \label{eq:gradH}
\end{align}
where the boundary integral terms across adjacent Voronoi cells cancel due to the continuity of the locational cost across cell boundaries \cite{cortes}, and $m_i(t) > 0$ and $\myvec{c}_i(t)$ are the time-varying Voronoi cell mass and centroid defined in \eqref{eq:cell_moments}.

The gradient of the KL divergence with respect to $\myvec{p}_i$ is obtained by differentiating \eqref{eq:KL} \cite{ZhengSpinelloCDC2024}:
\begin{align}
\frac{\partial D}{\partial \myvec{p}_i} &= \frac{1}{n-1}\left(\myvec{\Sigma}_{d}^{-1}-\myvec{\Sigma}_P^{-1}\right)\left(\myvec{p}_i-\myvec{\mu}_P\right) \nonumber
\\
& \qquad - \frac{1}{n} \myvec{\Sigma}_d^{-1}\left(\myvec{\mu}_{d}-\myvec{\mu}_P\right) \nonumber
\\
& = -\frac{1}{n-1}\myvec{\Sigma}_d^{-1}(\myvec{c}^D_i-\myvec{p}_i), \label{eq:gradD}
\end{align}
where the critical point $\myvec{c}^D_i$ associated with the statistical tracking objective is defined as
\begin{align}
\myvec{c}^D_i = \frac{n-1}{n} \myvec{\mu}_d + \frac{1}{n} \myvec{\mu}_P + \myvec{\Sigma}_d \myvec{\Sigma}_P^{-1}(\myvec{p}_i - \myvec{\mu}_P). \label{eq:cD}
\end{align}
Notice that $\myvec{c}^D_i = \myvec{p}_i$ for all $i \in \{1, \dots, n\}$ if and only if $\myvec{\mu}_P = \myvec{\mu}_d$ and $\myvec{\Sigma}_P = \myvec{\Sigma}_d$.

Combining \eqref{eq:gradH} and \eqref{eq:gradD}, the gradient of the composite performance index $J$ factorizes compactly as:
\begin{align}
\frac{\partial J}{\partial \myvec{p}_{i}} = \myvec{W}_i\left(\tilde{\myvec{c}}_i-\myvec{p}_i\right), \label{eq:gradJ}
\end{align}
where the symmetric weight matrix $\myvec{W}_i \in \mathbb{R}^{2 \times 2}$, the composite critical point $\tilde{\myvec{c}}_i \in \mathbb{R}^2$, and the vector $\myvec{c}^{HD}_{i} \in \mathbb{R}^2$ are defined, respectively, by
\begin{subequations}\label{eq:weight_system}
\begin{align}
\myvec{W}_i &= -2\alpha m_i \myvec{I}_{2} - \frac{\beta}{n-1} \myvec{\Sigma}_d^{-1}, \label{eq:weight} \\
\tilde{\myvec{c}}_i &= \myvec{W}^{-1}_i \myvec{c}^{HD}_i, \label{eq:modified_centroid} \\
\myvec{c}^{HD}_{i} &= -2\alpha m_i \myvec{c}_{i} - \frac{\beta}{n-1} \myvec{\Sigma}_d^{-1} \myvec{c}^D_i. \label{eq:cHD}
\end{align}
\end{subequations}
Because $m_i > 0$ and $\myvec{\Sigma}_d$ is symmetric positive definite, $\myvec{W}_i$ is strictly negative definite for all $\alpha, \beta > 0$, guaranteeing that $\myvec{W}_i^{-1}$ exists and is unique. Varying the weighting scalars governs the compromise between local locational coverage and global moment tracking: as $\alpha / \beta \to \infty$, $\tilde{\myvec{c}}_i \to \myvec{c}_i$ (centroidal Voronoi configuration), whereas as $\beta / \alpha \to \infty$, $\tilde{\myvec{c}}_i \to \myvec{c}_i^D$.

The matrix inverses in \eqref{eq:gradD} and \eqref{eq:weight_system} exist provided that $\myvec{\Sigma}_d$ and $\myvec{\Sigma}_P$ remain non-singular; geometrically, this ensures that the target distribution does not collapse onto a lower-dimensional segment and that the agents do not become strictly collinear or concentrated at a single point.

%-----------
\subsection{Non-Autonomous State-Feedback Law}

To drive the multi-agent system along the trajectories of the time-varying stationary points $\tilde{\myvec{c}}_i(t)$, we design a non-autonomous distributed feedback control law. Extending the drift-cancellation architecture of \cite{c6} to our multi-objective setting, the velocity control input of the $i$-th agent is defined as:
\begin{align} \label{eq:control_nonauto}
\myvec{u}_{i} = -\frac{\partial J / \partial \myvec{p}_{i}}{\Vert\partial J / \partial \myvec{p}_{i}\Vert^2}\left( \kappa  \Vert\tilde{\myvec{c}}_{i} -\myvec{p}_{i}\Vert^2 + \lambda_i \frac{\partial J}{\partial t}\right),
\end{align}
where $\kappa  > 0$ is a scalar feedback gain, and the distribution weights $\lambda_i$ are assigned proportionally to the squared configuration gradients:
\begin{align} \label{eq:lambda}
\lambda_i = \frac{\Vert\partial J / \partial \myvec{p}_{i}\Vert^2}{\sum_{j=1}^n\Vert\partial J / \partial \myvec{p}_{j}\Vert^2} = \frac{\Vert\myvec{W}_i\left(\tilde{\myvec{c}}_{i}-\myvec{p}_{i}\right)\Vert^2}{\sum_{j=1}^n\Vert\myvec{W}_j\left(\tilde{\myvec{c}}_{j}-\myvec{p}_{j}\right)\Vert^2},
\end{align}
which strictly satisfy $\sum_{i=1}^n \lambda_i = 1$ whenever the system is not at a stationary point. Whenever $\sum_{j=1}^n \Vert\partial J / \partial \myvec{p}_j\Vert^2 = 0$, we set $\myvec{u}_i(t) \triangleq \myvec{0}$ for all $i \in \{1, \dots, n\}$.

The explicit partial time derivative $\frac{\partial J}{\partial t} = \alpha\frac{\partial H}{\partial t} + \beta\frac{\partial D}{\partial t}$ is obtained by applying the chain rule to \eqref{eq:H} and \eqref{eq:KL}:
\begin{subequations}\label{eq:time_partials}
\begin{align}
\frac{\partial H}{\partial t} &= \sum_{i=1}^n \int_{\mathcal{V}_i} \|\myvec{q} - \myvec{p}_i\|^2 \frac{\partial \phi_d}{\partial t} \diff \Omega, \label{eq:dH_dt} \\
\frac{\partial D}{\partial t} &= (\myvec{\mu}_d-\myvec{\mu}_P)^\top \myvec{\Sigma}_d^{-1} \frac{\partial\myvec{\mu}_d}{\partial t} \nonumber \\
&\quad + \frac{1}{2} \tr \Biggl( \myvec{\Sigma}_d^{-1} \Bigl[ \myvec{I}_2 - (\myvec{\mu}_d-\myvec{\mu}_P)(\myvec{\mu}_d-\myvec{\mu}_P)^{\top} \myvec{\Sigma}_d^{-1} \nonumber \\
&\qquad\qquad - \myvec{\Sigma}_P\myvec{\Sigma}_d^{-1} \Bigr] \frac{\partial\myvec{\Sigma}_d}{\partial t} \Biggr), \label{eq:dD_dt}
\end{align}
\end{subequations}
where the partial time derivative of the target density $\phi_d$ in \eqref{eq:dH_dt} is given by
\begin{align}
& \frac{\partial \phi_d}{\partial t} = \phi_d \Biggl[ (\myvec{q}-\myvec{\mu}_d)^\top \myvec{\Sigma}_d^{-1} \frac{\partial\myvec{\mu}_d}{\partial t} \nonumber \\
& + \frac{1}{2}\tr \biggl( \myvec{\Sigma}_d^{-1} \Bigl[ (\myvec{q}-\myvec{\mu}_d)(\myvec{q}-\myvec{\mu}_d)^\top \myvec{\Sigma}_d^{-1}  - \myvec{I}_2 \Bigr] \frac{\partial \myvec{\Sigma}_d}{\partial t} \biggr) \Biggr]. \label{eq:dphid_dt}
\end{align}

\begin{lemma}\label{lemma:Jdot}
Consider the multi-agent system \eqref{eq:integrator} under the non-autonomous state-feedback control law \eqref{eq:control_nonauto}. The composite performance index $J(\myvec{P}, t)$ is monotonically non-increasing along the closed-loop system trajectories.
\end{lemma}

\begin{proof}
Differentiating $J(\myvec{P}(t), t)$ along the system trajectories yields:
\begin{align}\label{eq:Jdot}
\dot{J} = \sum_{i=1}^n \left(\frac{\partial J}{\partial \myvec{p}_i}\right)^\top \dot{\myvec{p}}_i + \frac{\partial J}{\partial t}.
\end{align}
Substituting the control law \eqref{eq:control_nonauto} into \eqref{eq:Jdot} and using the property $\sum_{i=1}^n \lambda_i = 1$ from \eqref{eq:lambda}:
\begin{align}\label{eq:Jdot_substitution}
\dot{J} &= \sum_{i=1}^n \left( -\kappa \|\tilde{\myvec{c}}_i - \myvec{p}_i\|^2 - \lambda_i \frac{\partial J}{\partial t} \right) + \frac{\partial J}{\partial t} \nonumber \\
&= -\kappa  \sum_{i=1}^n \|\tilde{\myvec{c}}_i - \myvec{p}_i\|^2 \leq 0.
\end{align}
Hence, $\dot{J} \le 0$, proving that $J$ is monotonically non-increasing.
\end{proof}

To prove that the agents asymptotically converge to the trajectories $\tilde{\myvec{c}}_i(t)$, we employ Barbalat's Lemma for non-autonomous systems:

\begin{lemma}[ Barbalat \cite{c24}] \label{lemma:Barbalat}
Let $V(\myvec{P}, t): \mathbb{R}^{2n} \times [0, \infty) \to \mathbb{R}$ be a continuously differentiable function. If:

\begin{enumerate}

\item $V(\myvec{P}, t)$ is bounded from below;

\item $\dot{V}(\myvec{P}, t) \leq 0$;

\item $\dot{V}(\myvec{P}, t)$ is uniformly continuous in time (satisfied if $\ddot{V}(\myvec{P}, t)$ is bounded);

\end{enumerate}

then $\lim_{t \to \infty} \dot{V}(\myvec{P}(t), t) = 0$.
\end{lemma}

\begin{proposition}\label{prop_nonauto}
Consider the multi-agent system \eqref{eq:integrator} operating under the non-autonomous feedback control law \eqref{eq:control_nonauto}. Assume that the communication network is fully connected so that agent positions $\myvec{p}_i$ are shared and the collective density $\phi_P$ in \eqref{eq:phip} can be computed. Then, the agent trajectories asymptotically converge to the trajectories of the time-varying stationary points $\tilde{\myvec{c}}_i(t)$, satisfying
\begin{align}
\lim_{t \to \infty} \|\tilde{\myvec{c}}_i(t) - \myvec{p}_i(t)\| = 0, \quad \forall i \in \{1, \dots, n\}.
\label{eq:convergenceCtilde}
\end{align}
\end{proposition}

\begin{proof}
Consider the candidate Lyapunov function:
\begin{align} \label{eq:V_nonauto}
V(\myvec{P}, t) := J(\myvec{P}, t).
\end{align}
We verify the three hypotheses of Lemma~\ref{lemma:Barbalat}:

\begin{enumerate}

\item Because the risk density $\phi_d > 0$ and the sensing cost $f(r_i) \geq 0$, the coverage metric satisfies $H \geq 0$. By the properties of the KL divergence, $D \geq 0$. Since $\alpha, \beta > 0$, $V(\myvec{P}, t) \geq 0$, establishing that $V$ is bounded from below by zero.

\item From Lemma~\ref{lemma:Jdot}, $\dot{V}(\myvec{P}, t) = \dot{J} = -\kappa \sum_{i=1}^n \|\tilde{\myvec{c}}_i - \myvec{p}_i\|^2 \leq 0$, satisfying the negative semi-definiteness requirement.

\item To establish that $\dot{V}$ is uniformly continuous, we prove that its second time derivative $\ddot{V}$ is bounded. Differentiating \eqref{eq:Jdot_substitution} with respect to time:
\begin{align} \label{eq:V_doubledot}
\ddot{V} &= - \sum_{i=1}^n \sum_{j=1}^n 2 \kappa (\tilde{\myvec{c}}_i - \myvec{p}_i)^\top \left( \frac{\partial \tilde{\myvec{c}}_i}{\partial \myvec{p}_j} - \myvec{I}_2 \delta_{ij} \right) \myvec{u}_j \nonumber
\\
&\quad - \sum_{i=1}^n 2 \kappa (\tilde{\myvec{c}}_i - \myvec{p}_i)^\top \frac{\partial \tilde{\myvec{c}}_i}{\partial t},
\end{align}
where $\delta_{ij}$ is the Kronecker delta. Because $\Omega$ is convex and compact, the agent positions $\myvec{p}_i$ and the Voronoi centroids $\myvec{c}_i$ are bounded. Moreover, since the cell mass satisfies $m_i(t) > 0$ on compact $\Omega$ and $\myvec{\Sigma}_d(t)$ is symmetric positive definite with bounded eigenvalues, the symmetric weight matrix $\myvec{W}_i = -2\alpha m_i \myvec{I}_2 - \frac{\beta}{n-1}\myvec{\Sigma}_d^{-1}$ is strictly negative definite and uniformly bounded away from singularity. By standard matrix norm inequalities \cite{bernstein2009matrix}, there exists a positive uniform lower bound $c_W = \inf_{t \ge 0, i} \sigma_{\min}(\myvec{W}_i(t)) > 0$ (where $\sigma_{\min}(\cdot)$ denotes the minimum singular value), such that $\|\myvec{W}_i \myvec{x}\| \ge c_W \|\myvec{x}\|$ for all $\myvec{x} \in \mathbb{R}^2$. Consequently, $\myvec{W}_i^{-1}$ exists and is uniformly bounded with $\|\myvec{W}_i^{-1}\| \le 1/c_W$ \cite{bernstein2009matrix}. Thus, the stationary points $\tilde{\myvec{c}}_i = \myvec{W}_i^{-1}\myvec{c}_i^{HD}$ and the tracking errors $(\tilde{\myvec{c}}_i - \myvec{p}_i)$ are bounded.

Decomposing the control law \eqref{eq:control_nonauto} into its feedback and feedforward components
\begin{align*}
  \myvec{u}_j^{\text{fb}}&:= - \kappa \frac{\partial J / \partial \myvec{p}_j}{\Vert \partial J / \partial \myvec{p}_j\Vert^2}  \Vert\tilde{\myvec{c}}_j - \myvec{p}_j\Vert^2 
  \\
  \myvec{u}_j^{\text{ff}}&:= - \frac{\partial J / \partial \myvec{p}_j}{\Vert\partial J / \partial \myvec{p}_j\Vert^2} \lambda_j \frac{\partial J}{\partial t}
\end{align*}
and using \eqref{eq:gradJ}, the feedback velocity magnitude satisfies:
\begin{align}
&\Vert \myvec{u}_j^{\text{fb}} \Vert = \left\Vert - \kappa  \frac{\partial J / \partial \myvec{p}_j}{\|\partial J / \partial \myvec{p}_j\|^2}  \Vert\tilde{\myvec{c}}_j - \myvec{p}_j\Vert^2 \right\Vert \nonumber 
\\
& \quad = \frac{\kappa  \Vert\tilde{\myvec{c}}_j - \myvec{p}_j\Vert^2}{\Vert\myvec{W}_j(\tilde{\myvec{c}}_j - \myvec{p}_j)\Vert} \le \frac{\kappa }{c_W} \Vert\tilde{\myvec{c}}_j - \myvec{p}_j\Vert,
\end{align}
which is bounded on $\Omega$ and vanishes as $\Vert\tilde{\myvec{c}}_j - \myvec{p}_j\Vert \to 0$.

For the feedforward drift cancellation term, we estimate its contribution to \eqref{eq:V_doubledot} in conjunction with the pre-factor $(\tilde{\myvec{c}}_i-\myvec{p}_i)^\top$. Using $\|\tilde{\myvec{c}}_i-\myvec{p}_i\| \le \|\partial J/\partial\myvec{p}_i\|/c_W$ and the definition of $\lambda_j$ in \eqref{eq:lambda}, we obtain
\begin{align*}
&\left\Vert(\tilde{\myvec{c}}_i-\myvec{p}_i)^\top \left( \frac{\partial \tilde{\myvec{c}}_i}{\partial \myvec{p}_j} - \myvec{I}_2 \delta_{ij} \right) \frac{\partial J/\partial\myvec{p}_j}{\Vert\partial J/\partial\myvec{p}_j\Vert^2} \left(-\lambda_j\frac{\partial J}{\partial t}\right) \right\Vert \\
&\quad \le \frac{1}{c_W}\left\Vert\frac{\partial \tilde{\myvec{c}}_i}{\partial \myvec{p}_j} - \myvec{I}_2 \delta_{ij}\right\Vert \frac{\|\partial J/\partial\myvec{p}_i\Vert \Vert \partial J/\partial\myvec{p}_j\Vert}{\sum_{\ell=1}^n\Vert \partial J/\partial\myvec{p}_\ell\|^2} \left\Vert\frac{\partial J}{\partial t}\right\Vert.
\end{align*}
Because 
\begin{align}
\sum_{i=1}^n \sum_{j=1}^n \left\Vert\frac{\partial J}{\partial\myvec{p}_i}\right\Vert \left\Vert\frac{\partial J}{\partial\myvec{p}_j}\right\Vert &= \left(\sum_{i=1}^n \left\Vert\frac{\partial J}{\partial\myvec{p}_i}\right\Vert\right)^2 \nonumber 
\\
& \le n \sum_{\ell=1}^n \left\Vert\frac{\partial J}{\partial\myvec{p}_\ell}\right\Vert^2,
\end{align}
the double sum over all agent pairs satisfies
\begin{align*}
\frac{\sum_{i,j=1}^n \Vert \partial J/\partial\myvec{p}_i\Vert \Vert \partial J/\partial\myvec{p}_j\Vert}{\sum_{\ell=1}^n\Vert\partial J/\partial\myvec{p}_\ell\Vert^2} \le n.
\end{align*}
Thus, the feedforward contribution to \eqref{eq:V_doubledot} remains uniformly bounded on $\Omega$ provided that $\partial J/\partial t$ and $\partial\tilde{\myvec{c}}_i/\partial\myvec{p}_j$ are bounded along the closed-loop trajectory.

Furthermore, the spatial Jacobian $\frac{\partial \tilde{\myvec{c}}_i}{\partial \myvec{p}_j}$ is bounded because the Voronoi spatial derivatives $\frac{\partial m_i}{\partial \myvec{p}_j^\top}$ and $\frac{\partial (m_i \myvec{c}_i)}{\partial \myvec{p}_j^\top}$ are finite on bounded cells \cite{c5}, and the derivatives of the sample statistics $\myvec{\mu}_P, \myvec{\Sigma}_P$ are bounded on compact $\Omega$.

Finally, the partial time derivative of $\tilde{\myvec{c}}_i$ is given by
\begin{align}\label{eq:dc_dt}
\frac{\partial \tilde{\myvec{c}}_i}{\partial t} = \frac{\partial \myvec{W}_i^{-1}}{\partial t}\myvec{c}_i^{HD} + \myvec{W}_i^{-1} \frac{\partial \myvec{c}_i^{HD}}{\partial t},
\end{align}
where the derivative of the matrix inverse satisfies $\frac{\partial \myvec{W}_i^{-1}}{\partial t} = - \myvec{W}_i^{-1} \frac{\partial \myvec{W}_i}{\partial t} \myvec{W}_i^{-1}$ \cite{bernstein2009matrix}, with
\begin{subequations}\label{eq:dc_dt_expansion}
\begin{align}
&\frac{\partial \myvec{W}_i}{\partial t} = -2\alpha \frac{\partial m_i}{\partial t} \myvec{I}_2 + \frac{\beta}{n-1}\myvec{\Sigma}_d^{-1}\frac{\partial \myvec{\Sigma}_d}{\partial t}\myvec{\Sigma}_d^{-1}, \label{eq:dW_dt}
\\
& \frac{\partial \myvec{c}_i^{HD}}{\partial t} = -2\alpha \frac{\partial (m_i \myvec{c}_i)}{\partial t} \nonumber
\\
& \quad + \frac{\beta}{n-1} \Biggl[ \myvec{\Sigma}_d^{-1}\frac{\partial \myvec{\Sigma}_d}{\partial t}\myvec{\Sigma}_d^{-1} \left( \frac{n-1}{n}\myvec{\mu}_d + \frac{1}{n}\myvec{\mu}_P \right) \nonumber
\\
&\quad \qquad  - \frac{n-1}{n}\myvec{\Sigma}_d^{-1}\frac{\partial \myvec{\mu}_d}{\partial t} \Biggr], \label{eq:dcHD_dt}
\end{align}
\end{subequations}
and the time derivatives of the Voronoi mass and first spatial moments are expressed as
\begin{subequations}
\begin{align}
\frac{\partial m_i}{\partial t} &= \int_{\mathcal{V}_i} \frac{\partial \phi_d}{\partial t} \diff \Omega, \\
\frac{\partial (m_i \myvec{c}_i)}{\partial t} &= \int_{\mathcal{V}_i} \myvec{q}\frac{\partial \phi_d}{\partial t} \diff \Omega.
\end{align}
\end{subequations}
Because $\Omega$ is compact and based on the boundedness conditions in Section~\ref{sec:formulation} the moment rates $\dot{\myvec{\mu}}_d$ and $\dot{\myvec{\Sigma}}_d$ are uniformly bounded, $\frac{\partial \phi_d}{\partial t}$ in \eqref{eq:dphid_dt} is bounded on $\Omega$, establishing that $\frac{\partial \tilde{\myvec{c}}_i}{\partial t}$ is finite.

Since all terms in \eqref{eq:V_doubledot} are bounded, $\ddot{V}(\myvec{P}, t)$ is bounded, establishing that $\dot{V}(\myvec{P}, t)$ is uniformly continuous in time. By Lemma~\ref{lemma:Barbalat}, $\lim_{t \to \infty} \dot{V}(\myvec{P}(t), t) = 0$, which implies \eqref{eq:convergenceCtilde}.

\end{enumerate}

\end{proof}
%--------------------------------------------

\section{\MakeUppercase{Simulation Results}}
\label{sec:simulation}

We validate the proposed non-autonomous state-feedback control framework through numerical simulations of a multi-agent team navigating an L-shaped tunnel. The simulation workspace $\Omega \subset \mathbb{R}^2$ is a square planar region with side length $150$ (in consistent non-dimensional units). A team of $n = 8$ kinematic agents is deployed with initial positions:
\begin{align*}
\myvec{p}_1(0) &= [33, 17]^\top, & \myvec{p}_2(0) &= [45, 35]^\top, \\
\myvec{p}_3(0) &= [54, 10]^\top, & \myvec{p}_4(0) &= [56, 24]^\top, \\
\myvec{p}_5(0) &= [23, 30]^\top, & \myvec{p}_6(0) &= [56, 19]^\top, \\
\myvec{p}_7(0) &= [49, 13]^\top, & \myvec{p}_8(0) &= [16, 48]^\top,
\end{align*}
yielding the initial empirical swarm moments $\myvec{\mu}_{P}(0) = [41.5, 24.5]^\top$, $\sigma_{Px}(0) = 15.6$, $\sigma_{Py}(0) = 12.7$, and $\rho_{P}(0) = -0.68$. 

%-------------
\begin{figure}[h!t]
\begin{center}
\includegraphics[width=0.8\columnwidth]{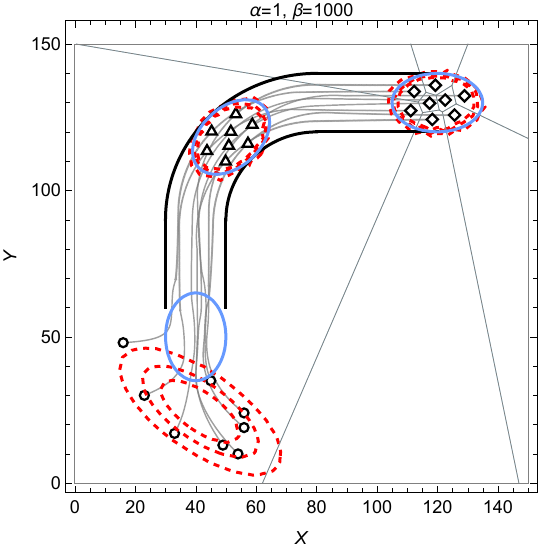}
\vskip -0.5pc
\caption{Trajectories of the multi-agent team for $t \in [0,142.8]$. The figure shows three snapshots of the system of agents, three level sets of their empirical Gaussian distribution in red, the $95\%$ confidence ellipse of the target density $\phi_d$ in blue, and the Voronoi tessellation in the final configuration.}
\label{fig:trajectories}
\end{center}
\vskip -1.5pc
\end{figure}
%-------------

The tunnel has a uniform width of $20$ units and comprises two straight corridors connected by a \ang{90} circular elbow. The centrelines of the straight corridors extend from $[40, 60]^\top$ to $[40, 90]^\top$ and from $[80, 130]^\top$ to $[120, 130]^\top$, respectively, joined by an arc centered at $[80, 90]^\top$ with a radius of $40$. 

The spatial boundary of the swarm formation is characterized by a constant confidence ellipse of the collective density \cite{ZhengSpinelloCDC2024}. Because the KL divergence term minimizes the mismatch between the swarm's collective density and the target distribution, confining the confidence ellipse of the target density within the tunnel ensures collision avoidance for the converged formation. In this scenario, the target density $\phi_d(\myvec{q}, t)$ is designed such that its $95\%$ confidence ellipse remains tangent to the tunnel boundaries, while its mean $\myvec{\mu}_d(t)$ traverses the centreline at a constant speed of $1\,\text{unit/s}$. The continuous dynamics are integrated in Wolfram Mathematica 15 using a forward Euler scheme with step size $\Delta t = 0.2$ over $t \in [0, 142.8]$. The control gain is set to $\kappa  = 2$, and the simulations are conducted under two comparative weighting sets: $(\alpha = 0.1, \beta = 1000)$ and $(\alpha = 1, \beta = 1000)$.

%-----------------
\begin{figure}[h!t]
\centering
\begin{subfigure}[b]{0.95\columnwidth}
  \centering
  \includegraphics[width=0.9\linewidth]{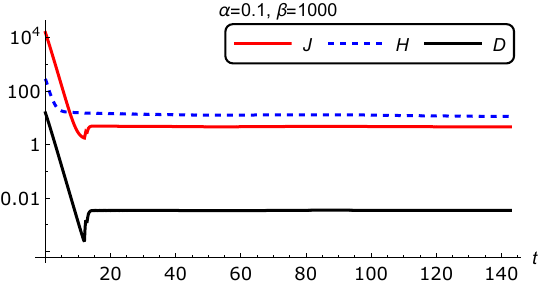}
  \caption{$\alpha =0.1$, $\beta=1000$}
  \label{fig:2a}
\end{subfigure}
\vskip 0.5pc
\begin{subfigure}[b]{0.95\columnwidth}
  \centering
  \includegraphics[width=0.9\linewidth]{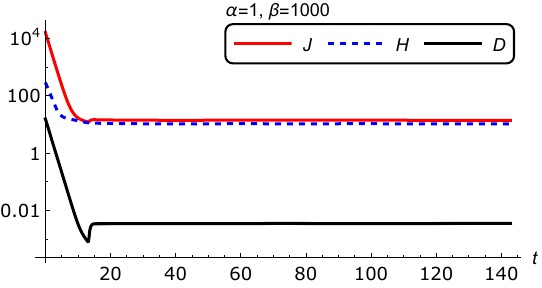}
  \caption{$\alpha =1$, $\beta=1000$}
  \label{fig:2b}
\end{subfigure}
\caption{Time history of the performance index $J$ in \eqref{eq:J}, coverage metric $H$ in \eqref{eq:H}, and KL divergence $D(\phi_P \Vert \phi_d)$ in \eqref{eq:KL} (logarithmic scale) for two sets of weights.}
\label{fig:performance indices}
\end{figure}
%-----------

The resulting agent trajectories for $\alpha = 1, \beta = 1000$ are depicted in Fig.~\ref{fig:trajectories}, showing initial positions (circles), intermediate states (triangles), and final positions (diamonds) along with the Voronoi tessellation at $t = 142.8$. The dashed red contours represent the swarm's empirical density $\phi_P$, while the blue ellipse indicates the $95\%$ confidence boundary of $\phi_d$. As predicted, the controller steers the formation smoothly through the curved elbow while ensuring all agents remain confined within the tunnel boundaries.

%-----------------
\begin{figure}[h!t]
\centering
\begin{subfigure}[b]{0.95\columnwidth}
  \centering
  \includegraphics[width=0.9\linewidth]{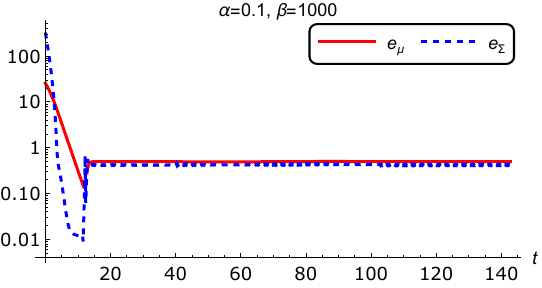}
  \caption{$\alpha =0.1$, $\beta=1000$}
  \label{fig:3a}
\end{subfigure}
\vskip 0.5pc
\begin{subfigure}[b]{0.95\columnwidth}
  \centering
  \includegraphics[width=0.9\linewidth]{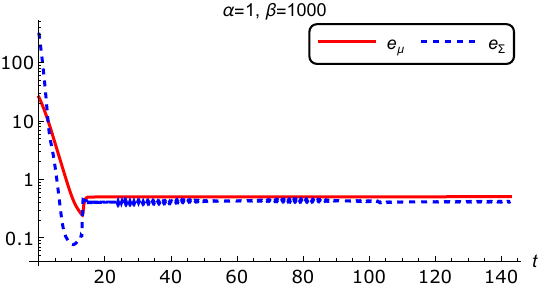}
  \caption{$\alpha =1$, $\beta=1000$}
  \label{fig:3b}
\end{subfigure}
\caption{Moment tracking errors: mean error $e_{\mu} = \|\myvec{\mu}_d - \myvec{\mu}_P\|$, and covariance Frobenius error $e_{\Sigma} = \|\myvec{\Sigma}_d - \myvec{\Sigma}_P\|_F$ for two sets of performance index weights.}
\label{fig:error moments}
\end{figure}
%-----------

The time histories of the composite cost $J$ in \eqref{eq:J}, coverage metric $H$ in \eqref{eq:H}, and KL divergence $D$ in \eqref{eq:KL} are displayed on a logarithmic scale in Fig.~\ref{fig:performance indices} for both weighting cases. In both regimes, the composite index $J$ decreases monotonically along the closed-loop trajectories, corroborating Lemma~\ref{lemma:Jdot}. Meanwhile, $H$ and $D$ exhibit brief transient trade-offs during initial formation steering before stabilizing at steady-state values.

Figure~\ref{fig:error moments} depicts the swarm moment tracking errors: the mean error $e_{\mu} = \|\myvec{\mu}_d - \myvec{\mu}_P\|$ and the covariance Frobenius error $e_{\Sigma} = \|\myvec{\Sigma}_d - \myvec{\Sigma}_P\|_F$. The small non-zero residual in the steady-state moment errors stems from the multi-objective trade-off, as the non-zero locational coverage penalty $\alpha H$ prevents the swarm from matching the target distribution moments exclusively.

\begin{figure*}[t]
\centering
\begin{subfigure}[b]{0.32\textwidth}
  \centering
  \includegraphics[width=0.9\linewidth]{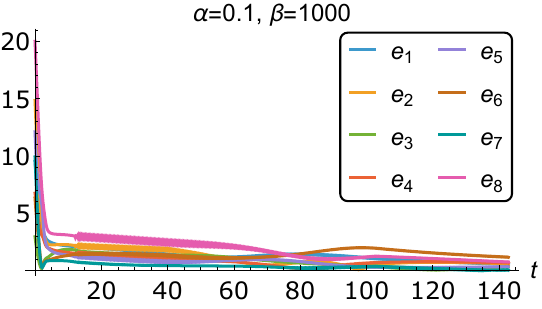}
  \caption{$\|\myvec{c}_i - \myvec{p}_i\|$}
  \label{fig:err_c1}
\end{subfigure}\hfill
\begin{subfigure}[b]{0.32\textwidth}
  \centering
  \includegraphics[width=0.9\linewidth]{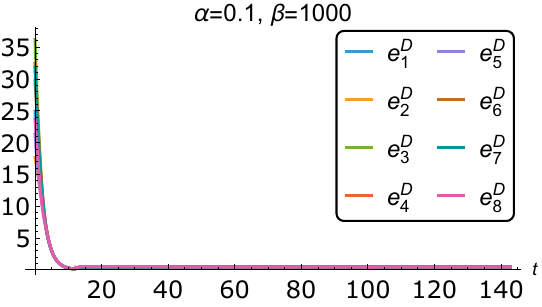}
  \caption{$\|\myvec{c}_i^D - \myvec{p}_i\|$}
  \label{fig:err_cD1}
\end{subfigure}\hfill
\begin{subfigure}[b]{0.32\textwidth}
  \centering
  \includegraphics[width=0.9\linewidth]{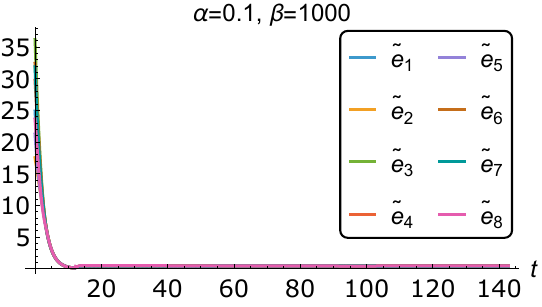}
  \caption{$\|\tilde{\myvec{c}}_i - \myvec{p}_i\|$}
  \label{fig:err_ctilde1}
\end{subfigure}
\caption{Tracking error profiles: (a) offset from Voronoi centroids, (b) offset from moment targets, and (c) convergence to composite stationary points for the set of weights $\alpha=0.1$ and $\beta=1000$ in the performance index \eqref{eq:J}.}
\label{fig:tracking_errors1}
\end{figure*}

\begin{figure*}[t]
\centering
\begin{subfigure}[b]{0.32\textwidth}
  \centering
  \includegraphics[width=0.9\linewidth]{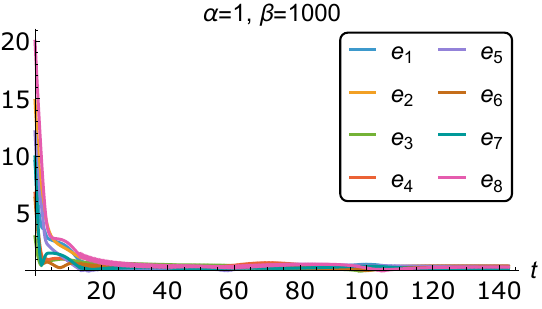}
  \caption{$\|\myvec{c}_i - \myvec{p}_i\|$}
  \label{fig:err_c2}
\end{subfigure}\hfill
\begin{subfigure}[b]{0.32\textwidth}
  \centering
  \includegraphics[width=0.9\linewidth]{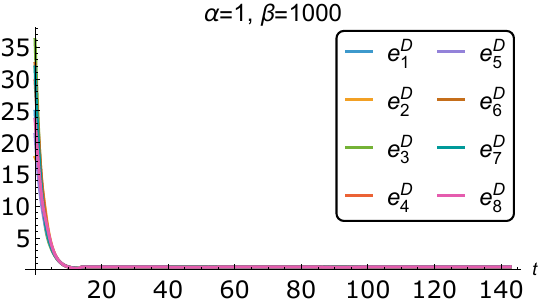}
  \caption{$\|\myvec{c}_i^D - \myvec{p}_i\|$}
  \label{fig:err_cD2}
\end{subfigure}\hfill
\begin{subfigure}[b]{0.32\textwidth}
  \centering
  \includegraphics[width=0.9\linewidth]{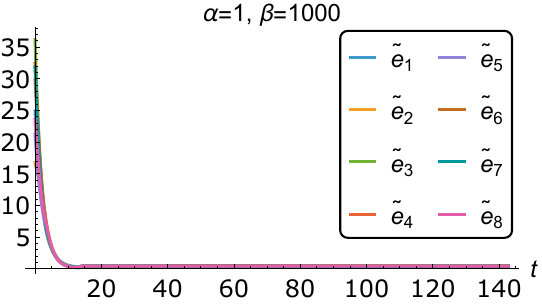}
  \caption{$\|\tilde{\myvec{c}}_i - \myvec{p}_i\|$}
  \label{fig:err_ctilde2}
\end{subfigure}
\caption{Tracking error profiles: (a) offset from Voronoi centroids, (b) offset from moment targets, and (c) convergence to composite stationary points for the set of weights $\alpha=1$ and $\beta=1000$ in the performance index \eqref{eq:J}.}
\label{fig:tracking_errors2}
\end{figure*}

The individual agent tracking errors with respect to the Voronoi centroids ($\|\myvec{c}_i - \myvec{p}_i\|$), moment targets ($\|\myvec{c}_i^D - \myvec{p}_i\|$), and composite stationary points ($\|\tilde{\myvec{c}}_i - \myvec{p}_i\|$) are presented in Figs.~\ref{fig:tracking_errors1} and \ref{fig:tracking_errors2} for $\alpha = 0.1$ and $\alpha = 1$, respectively. In both cases, the error with respect to the composite critical point, $\|\tilde{\myvec{c}}_i(t) - \myvec{p}_i(t)\|$, vanishes asymptotically to zero for all $i \in \{1, \dots, n\}$, providing direct numerical verification of Proposition~\ref{prop_nonauto}. Due to the heavy weighting on distribution matching ($\beta \gg \alpha$), the composite stationary points are positioned close to $\myvec{c}_i^D$, resulting in small moment offsets $\|\myvec{c}_i^D - \myvec{p}_i\|$ while maintaining non-zero offsets from pure Voronoi centroids $\|\myvec{c}_i - \myvec{p}_i\|$. Increasing $\alpha$ from $0.1$ to $1$ increases the priority on locational sensing, which reduces the distance to the Voronoi centroids in Fig.~\ref{fig:err_c2} compared to Fig.~\ref{fig:err_c1}, validating the theoretical interpolation property in \eqref{eq:weight_system}.

%====================
\section{\MakeUppercase{Conclusion}}
\label{sec:conclusion}

We have presented a non-autonomous optimal state-feedback control framework for kinematic multi-agent formations. The approach minimizes a composite objective combining a Voronoi-based area coverage metric with the Kullback--Leibler divergence between the swarm's empirical density and a time-varying target Gaussian distribution. While the coverage metric promotes uniform locational sensing, the KL divergence enables macroscopic control of the formation's shape, orientation, and spatial dispersion through the target moments. Asymptotic convergence of the agent trajectories toward the evolving stationary points was established using Barbalat's Lemma. Numerical simulations of navigation through an L-shaped tunnel demonstrated that confining the target density's confidence ellipse enables collision-free navigation in restricted environments. Future work will investigate extending this framework to distributed, proximity-based communication graphs as well as second-order agent dynamics with actuation constraints.

%============================
\section*{DECLARATIONS}

\subsection*{Conflict of Interest}
The authors declare that there are no competing financial interests or personal relationships that could have appeared to influence the work reported in this paper.

\subsection*{Authors' Contributions}
Ruiming Zheng developed the methodology, carried out the simulations, and wrote the initial draft of the manuscript. Davide Spinello conceptualized the research, contributed to the theoretical formulation and mathematical proofs, and critically revised the manuscript.

\subsection*{Funding}
This research was supported in part by the Natural Sciences and Engineering Research Council of Canada (NSERC).

\subsection*{Data Availability}
All simulations have been run in Wolfram Mathematica 15. The raw data are available upon request to the authors.

\subsection*{Use of AI Tools}
During the preparation of this manuscript, the authors used Gemini Notebook to assist with LaTeX formatting, bibliography management, and language editing. The authors reviewed and edited all outputs, verified the mathematical derivations and simulation results, and take full responsibility for the content and integrity of the published work.

%======================
\bibliographystyle{ieeetr} %% IJCAS sequential numeric bracketed reference style
\bibliography{references}
\end{document}